\documentclass[fleqn,usenatbib]{mnras}

\usepackage{newtxtext,newtxmath}
\usepackage[T1]{fontenc}

\DeclareRobustCommand{\VAN}[3]{#2}
\let\VANthebibliography\thebibliography
\def\thebibliography{\DeclareRobustCommand{\VAN}[3]{##3}\VANthebibliography}

\usepackage{graphicx}
\usepackage{amsmath}

\newcommand{\logg}{\log g}
\newcommand{\mh}{[\mathrm{M/H}]}
\newcommand{\feh}{[\mathrm{Fe/H}]}
\newcommand{\afe}{[\alpha/\mathrm{Fe}]}
\newcommand{\Msun}{\mathrm{M}_{\odot}}

\newcommand{\teff}{T_{\mathrm{eff}}}

\newcommand{\orcidlink}[1]{\protect\href{https://orcid.org/#1}{\textsuperscript{\protect\includegraphics[width=8pt]{Figs/orcid.png}}}}

\title[Dissecting Galactic stellar populations with asteroseismically calibrated ages and Gaia DR4 spectroscopy]{Gaia DR4: Asteroseismically calibrated age, stellar evolutionary states, alpha bimodality, kinematics, extreme mass loss and solar twins among 4 million giants}

\author[D. Stello et al.]{
Dennis Stello$^{1,2}$\thanks{E-mail: d.stello@unsw.edu.au},
Marc Hon$^{3}$,
Daniel Hey$^{4}$,
Alejandra Recio-Blanco$^{5}$,
Pedro A. Palicio$^{5,6,7}$,
\newauthor
Pavadol Yamsiri$^{2}$, and
Joss Bland-Hawthorn$^{2}$
\\
$^{1}$School of Physics, University of New South Wales, Sydney, NSW 2052, Australia\\
$^{2}$Sydney Institute for Astronomy, School of Physics, University of Sydney, NSW 2006, Australia\\
$^{3}$Department of Physics, National University of Singapore, 21 Lower Kent Ridge Road, Singapore 119077, Singapore\\
$^{4}$Institute for Astronomy, University of Hawai‘i, 2680 Woodlawn Drive, Honolulu, HI 96822, USA\\
$^{5}$Universit\'e C\^ote d'Azur, Observatoire de la C\^ote d'Azur, CNRS, Laboratoire Lagrange, Nice, France\\
$^{6}$IAC - Instituto de Astrofísica de Canarias, Vía Láctea s/n, 38200 La
Laguna S.C., Tenerife, Spain\\
$^{7}$Department of Astrophysics, University of La Laguna, Vía Láctea
s/n, 38200 La Laguna S.C., Tenerife, Spain
}

\date{Accepted XXX. Received YYY; in original form ZZZ}
\pubyear{2026}

\begin{document}
\label{firstpage}
\pagerange{\pageref{firstpage}--\pageref{lastpage}}
\maketitle

\begin{abstract}
Gaia Data Release 4 provides atmospheric parameters via the GSP-Spec pipeline for about 35 million stars, of which 4 million are red giants with asteroseismically calibrated $\logg$ and mass estimates. Here we analyze all the red giants with a focus on a ``golden sample'' of 0.5 million that have GSP-Spec signal-to-noise ratios above 100. We use simple stellar populations to classify individual stars as red giant branch or post-red giant branch stars on the basis of their positions in the surface gravity vs. effective temperature (Kiel) diagram.
We use abundances calibrated to the APOGEE scale and evolutionary-state-specific BaSTI tracks to infer ages, and we place these ages on a scale defined by seismic benchmarks.  Our full-sky age map of the Galaxy agrees with astrophysical expectations.  We find a distinct cool red giant branch and red clump population.  This population is older and more $\alpha$-enhanced than the main (hotter) population. Its stars rotate more slowly around the Galaxy, reach smaller Galactocentric pericentres and attain greater heights above the Galactic plane. The effective temperature offset between the two $\afe$ populations depends on $\logg$ and is larger than predicted by stellar models.
We see clear evidence of metallicity- and $\afe$-dependent mass loss, and find a large group of candidate stripped stars that may have undergone extreme mass loss. Our mass, age and chemical abundance information allows us to identify 129 genuine solar siblings and 100 evolved solar twins.
\end{abstract}


\section{Introduction}
Stellar ages underpin much of stellar and Galactic astronomy.  Obtaining ages requires stellar models, and hence their accuracy ultimately rely on the assumptions about the physics included in those models.  However, the precision of stellar ages depends strongly on the precision of the observed properties and their sensitivity to the astrophysics that traces age-related evolution.

The revolution in quality and quantity of stellar data, over the past decade or two, has made it possible to obtain stellar ages for large ensembles of field stars \citep{Xiang2017,Casali2019}.
A highlight has been the synergy between large spectroscopic and asteroseismic surveys \citep{Silva18,Miglio2021,Boulet2024,SchonhutStasik2024,Warfield2024,Pinsonneault2025}. 
It has led to a benchmark for stellar ages, which has enabled detailed studies into the structure and evolution of the Galaxy 
\citep[e.g.][]{Ness2016,Sharma19}.
This has been further boosted by the photometric, spectroscopic, and kinematic data of millions of stars observed by Gaia \citep{GaiaMission2016,Sanders2018,Xiang2022}
revealing signatures in chemical and kinematic space from different Galactic populations \citep{GaiaDR3,RecioBlanco2024}.
These results have largely been based on field red giants because they are numerous and luminous, making them ideal for high signal-to-noise spectroscopic and asteroseismic detections, even in very distant regions of the Galaxy \citep{Hey2023}. 

\begin{figure*}
 \includegraphics[width=\textwidth]{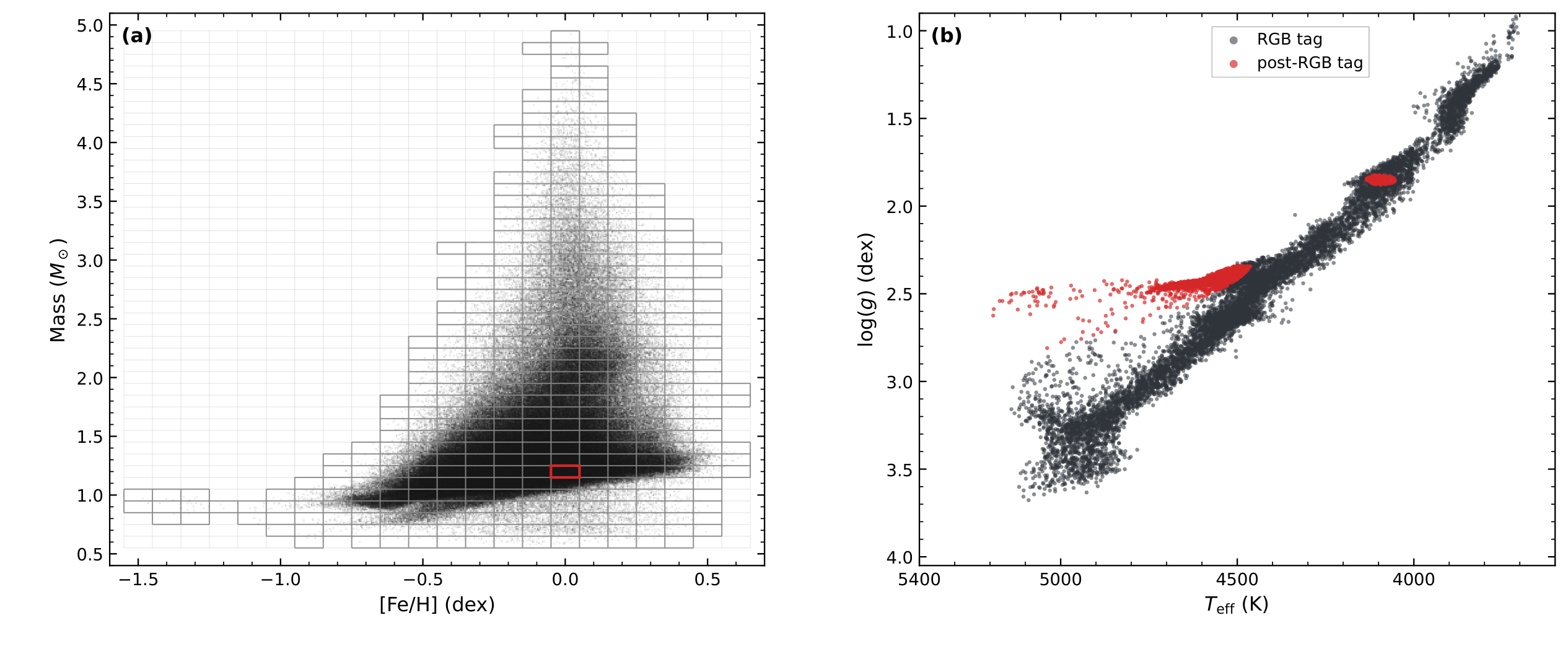}
 \caption{(a) Mass-metallicity distribution of our golden sample. The grid shows the "mono" mass-metallicity bins used to tag evolutionary states from simple stellar population Kiel diagrams. Cells that contain stars are highlighted. (b) Kiel diagram of the red cell indicated in panel (a). Stars tagged as post red giant branch (RGB) are shown in red.}
 \label{fig:evolstate}
\end{figure*}

Obtaining precise ages for field red giants poses a number of challenges, including their often ambiguous evolutionary state. This is because first-ascent giants (on the red giant branch) and helium burning giants (in the red clump or asymptotic branch) can occupy seemingly similar regions in the Hertzsprung-Russell or Kiel diagrams, given the typical measurement precision of effective temperature, luminosity, surface gravity and chemical composition.  Only for simple stellar populations, like star clusters, can we unambiguously distinguish these evolutionary states.  
In rare cases with exceptionally high-quality asteroseismic data, typically from Kepler \citep{Borucki07}, one can detect the evolutionary phase through  differences in the stellar core structure revealed by so-called mixed oscillation modes \citep{Bedding11,Mosser14,Vrard2025}; this serves as the gold standard for other methods. 
Another issue affecting precise age dating of giants is the mass loss that occurs near the tip of the red giant branch. The physics is poorly understood and mainly modelled by a simple parametrisation dependent only on luminosity, mass, and radius \citep{Reimers75}. However, recent studies have shown that the amount of mass loss follows a non-monotonic behaviour with metallicity \citep{Howell25,Brogaard24,LiYaguang25}.

\citet{Hon2026} combined asteroseismology with Gaia spectroscopy of a large numbers of stars \citep{Palicio26}.  They obtained asteroseismically-calibrated $\logg$ 
from the Gaia GSP-Spec spectroscopic values of four million giants with typical precisions of $\sigma_{\logg}\sim 0.07\,$ dex
for their high signal-to-noise spectroscopic golden sample of 0.5 million stars. 
This enabled them to obtain high-definition Kiel diagram locations of key features, such as the red giant branch bump, red clump, and the asymptotic giant branch bump, as well as masses with a precision of about 15\% and a mass scale that agrees with asteroseismic benchmarks to within 3\%. 

Here we take advantage of the precise $\logg$ and masses from the \citet{Hon2026} catalogue to derive ages for about 4 million red giants  observed by Gaia. 
We use the high-precision masses and Gaia GSP-Spec metallicities to form simple stellar populations, which enables us to classify stars as red giants branch and post-red giants branch stars. We also transform the GSP-Spec abundances to the APOGEE scale before deriving our ages.  We use multi-dimensional Gaia data including our ages to study features in the Kiel diagram, which we link to Galactic populations, and demonstrate that our dataset can be used to study the red giant branch mass loss and its metallicity dependence. 
We further use our data to identify solar siblings and evolved solar twins.

\section{Data selection}
\label{sec:data_analysis}
Our input catalogue comprises four million stars with seismically calibrated surface gravities and masses from \citet{Hon2026}, which was based on the GSP-Spec catalogue by \citet{Palicio26} whose uncalibrated spectroscopic parameters ($\teff$, $\feh$, and $\afe$) we also adopt, unless specifically stated otherwise.  Following \citet{Hon2026}, we selected a golden sample of 526,781 stars by imposing further spectroscopic quality cuts\footnote{\texttt{all\_source\_rvs.rvs\_spec\_sig\_to\_noise} $> 100$ \texttt{AND}\newline\texttt{ap\_rvs.logchisq\_gspspec} $< -3.7$ \texttt{AND}\newline$(\texttt{ap\_rvs.mh\_gspspec\_upper} - \texttt{ap\_rvs.mh\_gspspec\_lower})/2 < 0.025$}: S/N $>100$, $\log(\chi^2)<-3.7$ and $\sigma_\mathrm{[Fe/H]}<0.025\,$dex. This is the sample shown in the figures.  Cross-matching with the Gaia kinematics yielded 492,055 stars.

\section{Stellar evolutionary states}
\begin{figure*}
 \includegraphics[width=\textwidth]{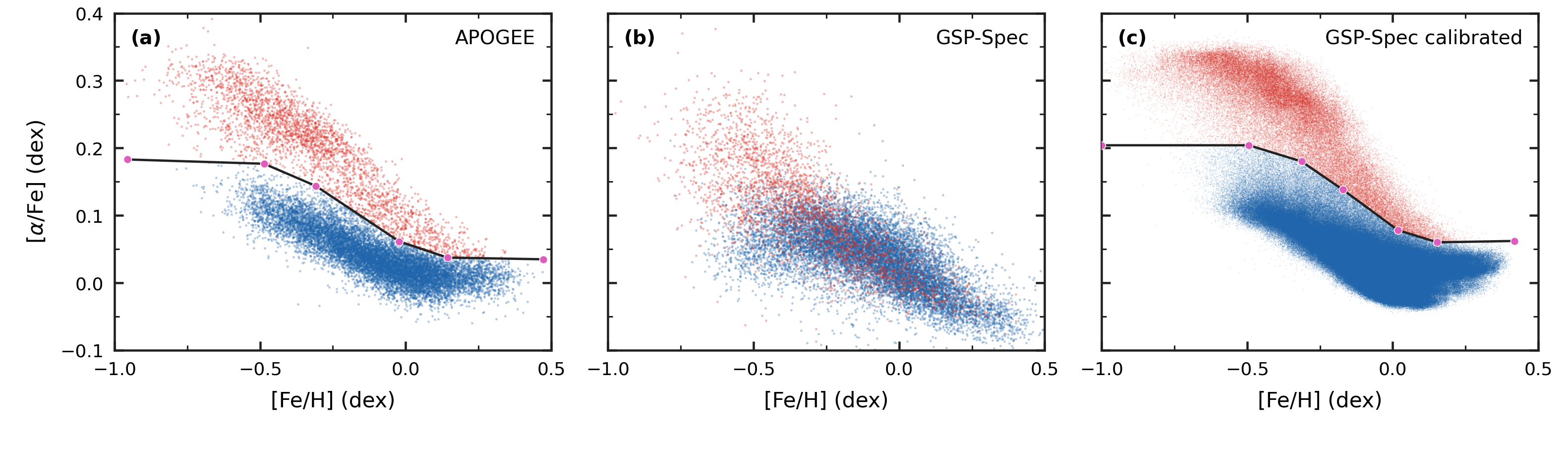}
 \caption{The $\afe$-$\feh$ plane. (a) Values taken from APOGEE DR17 for stars in our golden sample. The curve shows a fiducial to tag stars as high- or low-$\alpha$ used to colour the stars in both panels (a) and (b). (b) The same stars as in panel (a) but values taken from Gaia GSP-Spec \citep{Palicio26}. (c) Calibrated GSP-Spec values using our calibration  (see text).  The curve shows the fiducial used to tag the stars into  the high- and low-$\alpha$ populations used in the rest of this work.}
 \label{fig:alpha-feh}
\end{figure*}
To obtain precise ages of red giants, we first need to know their evolutionary state to correctly account for mass loss near the tip of the red giant branch and the additional time that stars spend evolving beyond the red giant branch. These later phases 
can have an effective temperature and surface gravity similar to their earlier (younger) hydrogen burning counterparts \citep[][Fig.~18]{Pinsonneault14}. Hence for field stars, which typically span a range of masses, metallicities and ages, helium burning giants can be difficult to identify robustly from an ensemble.  
However, due to the high precision of both the masses from \citet{Hon2026} and the metallicities from \citet{Palicio26}, we can create mono mass-metallicity populations akin to stellar clusters.  This allows us to tag red giant branch and post red giant branch stars. 

We split our sample into non-overlapping mass-metallicity bins so that each star appeared exactly once. We use $0.1\,$dex bins in metallicity (spanning $-1.5<\mathrm{[Fe/H]}<+0.6$) and $0.1\,\mathrm{M}_\odot$ bins in mass (spanning $0.6<M/\mathrm{M}_\odot<4.9$).  The binning relative to the mass-metallicity distribution of the golden sample is shown in Figure~\ref{fig:evolstate}a.
For each mass-metallicity bin, we classified stars as either red giant branch (tag 1) or post-red giant branch  (tag 2, comprising core-helium burning stars or the asymptotic giant branch bump) using the following approach.  

First, non-rotating, scaled-solar MIST v2.5 tracks \citep{Choi2016,Dotter2016} were separated into red giant branch, core-helium-burning, and early-asymptotic giant branch sections\footnote{We used MIST tracks because they identify evolutionary phases in detail.}. The complete set of model sections was aligned with the observed Kiel diagram using a common three-parameter transformation: a temperature offset, a linear gravity-dependent temperature correction, and a gravity offset. These three corrections were selected by maximising the overlap between the evolutionary-time-weighted model distribution (giving more weight to slowly evolving sections) and the observed stellar-density distribution. 
This transformation ensured that the data determined the overall placement of the tracks while MIST retained control of the relative locations of the red giant branch and post-red giant branch sequences.

After this alignment, we constructed a separate model-predicted density distribution for each evolutionary phase. Each 
model-track segment was weighted by the time spent along that segment, so that phases in which stars evolve slowly or temporarily accumulate contributed more strongly than rapidly evolving phases. The predictions were averaged over neighbouring model masses 
and interpolated in metallicity. Evaluating the 
density distributions at the observed $\teff$ and $\logg$ of each star gave normalized red giant branch, core-helium-burning, and early-asymptotic giant branch probabilities; the latter two were summed to obtain the MIST-based post-red giant branch probability, $p_{\rm post,MIST}$.

Separately, in each mass–metallicity bin, we used the observed stellar distribution to locate and validate a core-helium-burning concentration near 
the clump location predicted by MIST.  The peak was measured using $0.040\,$dex smoothing. 
Its $\teff$ centre and widths, $\sigma_T$ and $\sigma_g$, were then measured from the observed stars around that gravity peak. 
We then derived a per-star clump score as the MIST core-helium-burning probability multiplied by a 2D Gaussian centred on the observed clump, with scales $5\sigma_T$ and $1.5\sigma_g$. This score was set to zero on the more luminous side of $\logg_\mathrm{clump}-2\sigma_g$ because stars above the clump generally are more likely to be in the red giant branch phase.
Luminous stars were classified as post-red giant branch only when they occupied an asymptotic giant branch-bump concentration. Such a concentration required (1) at least 150 stars in the mass-metallicity bin, (2) at least 20 stars in the bump, (3) a local density excess above 50\%, 
(4) compatible features in adjacent mass-metallicity bins, 
and (5) a corresponding concentration in luminosity. 
The individual asymptotic giant branch bump score was the measured local density excess fraction multiplied by a two-dimensional Gaussian with widths of 85 K and 0.060 dex around the observed bump centre. The clump and bump scores were combined into a morphology score, \(S_{\rm morph}=1-(1-S_{\rm clump})(1-S_{\rm bump})\).

The final classification scheme compared this morphology score with the time-weighted MIST probability  that the star was post-red giant branch, $p_{\rm post,MIST}$. Because the morphology score already included model guidance and the MIST tracks had been aligned using the observed distribution, these quantities were not independent and were therefore not multiplied. Instead, the larger was retained. Below $1.8\,M_\odot$\footnote{This mass threshold was chosen because higher-mass stars are much more likely to be in the post red giant branch phase \citep[e.g.][]{Stello17SONG}.}, the conservative luminous-side restrictions were applied (all stars were classified as  red giant branch unless they were in the asymptotic giant branch bump); at higher masses, the full MIST score was used at every gravity. Stars with a final classification score of at least 0.5 received the post red giant branch tag.  This classification resulted in 298,459 red giant branch and 193,596 post red giant branch stars.

The ($M/\mathrm{M}_\odot=1.2$, $\mathrm{[Fe/H]}=0.0\,$dex) bin Kiel diagram is shown as an example of the evolutionary state tagging in Figure~\ref{fig:evolstate}b.
This tagging is not perfect, as evident in this example by the incorrectly tagged red giant branch stars near the asymptotic giant branch bump and at the very cool end of the red clump. However, we confirm that our conclusions from the following ensemble analyses are not affected by these relatively small numbers of tagging errors.  

For verification, we cross-matched our stars with the APOKASC-3 sample \citep{Pinsonneault2025}, which has gold-standard evolutionary state classifications based on the asteroseismic mixed-mode period spacing from \citet{Vrard2025}. We found that our evolutionary states agree in at least 90\% of cases for both the red clump and the red giant branch. We note that this tests only the narrower parameter space spanned by APOKASC-3.  We regard our asymptotic giant branch bump classifications as the least certain.

\begin{figure}
 \includegraphics[width=8.5cm]{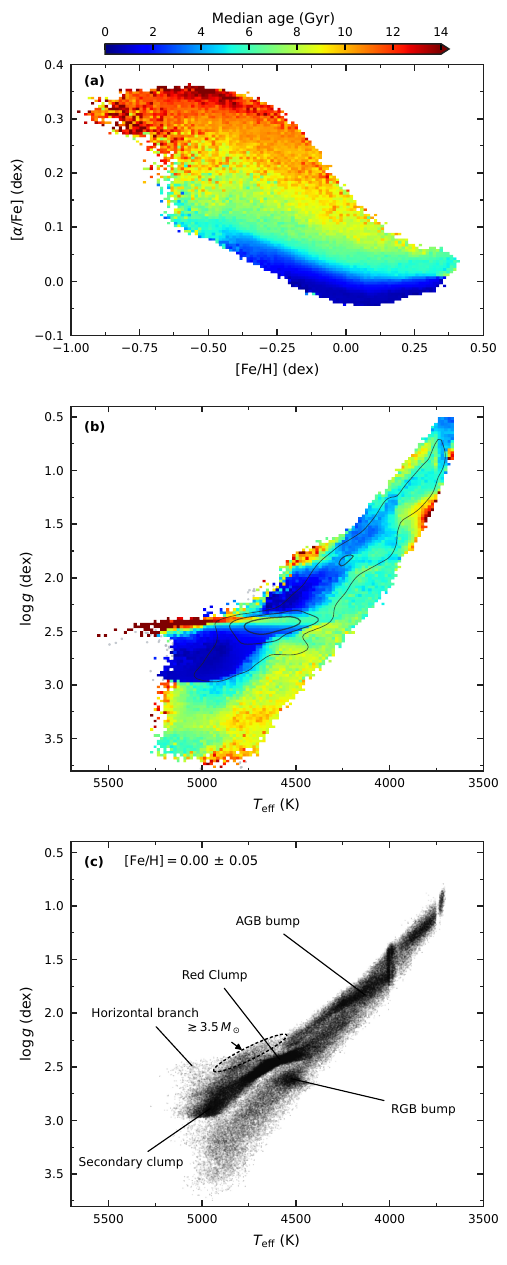}
 \caption{(a) The $\afe$-$\feh$ plane for our golden sample colour-coded by local median age. (b) Kiel diagram of the same sample. Contours indicate high-density regions. (c) Kiel diagram of a narrow solar metallicity bin with key evolutionary phases indicated for different stellar masses to guide the eye \citep[see][Fig.~2]{Hon2026}. The vertical overdensities at $3750\,$K and $4000\,$K are discussed in Section~\ref{sec:double-ridge}.}
 \label{fig:age_kiel}
\end{figure}

\section{The $\afe$-$\feh$ plane}
To derive reliable ages we also need to ensure that the $\afe$ abundance of the observed stars is defined as closely as possible to that of our models. On one hand, the GSP-Spec $\afe$ is derived from a global analysis of the RVS spectra within the full wavelength domain. The  CaII triplet dominates the GSP-Spec $\afe$ measurement, which therefore primarily traces [Ca/Fe] \citep{RecioBlanco2023}. GSP-Spec also provides individual abundances for other $\alpha$-elements, such as Mg, Si, S and Ti, but for fewer stars. On the other hand, the BaSTI $\alpha$-enhanced mixture is constructed by uniformly enhancing the abundances of O, Ne, Mg, Si, S, Ca, and Ti with respect to Fe \citep{Pietrinferni2021}. Of these $\alpha$-elements, Mg has the strongest impact on the opacity of the stellar atmosphere, and therefore on its effective temperature, as Mg is a significant electron donor. 
In addition, at fixed metallicity, elements produced mainly by Type II supernovae, such as Mg, show a larger difference in [X/Fe] between high- and low-$\alpha$ stars than do elements with a significant Type Ia contribution, such as Ca \citep{Prantzos2023}. 

For all these reasons, before calculating ages, we performed a transformation of the GSP-Spec $\afe$-$\feh$ plane to match the one of APOGEE. The APOGEE $\afe$ diagnostic is more representative of  [Mg/Fe] because Mg lines are among the strongest individual atomic absorption features in APOGEE spectra \citep{Smith2021}. This transformation allowed us to classify stars more reliably as high- or low-$\alpha$, and to obtain $\afe$ values that were more representative of those used in our models for the age calculations (Section~\ref{sec:ages}).
Figure~\ref{fig:alpha-feh}a shows the $\afe$-$\feh$ plane from APOGEE for the stars that overlap our golden sample, where we used a fiducial dividing line to classify stars as high- or low-$\alpha$.  Figure~\ref{fig:alpha-feh}b shows the stars using the GSP-Spec values colour-coded by the APOGEE-based tags. The GSP-Spec $\afe$ values are clearly compressed to a narrower range, as expected from the [Ca/Fe] diagnostic, resulting in the high- and low-$\alpha$ sequences not being well separated and even completely merged for $\feh\gtrsim-0.3\,$dex. This would lead to too young ages for the high-$\alpha$-sequence stars (which are the oldest), due to the way we calculate the ages using fixed masses (Section~\ref{sec:ages}).   

\begin{figure*}
 \includegraphics[width=12cm]{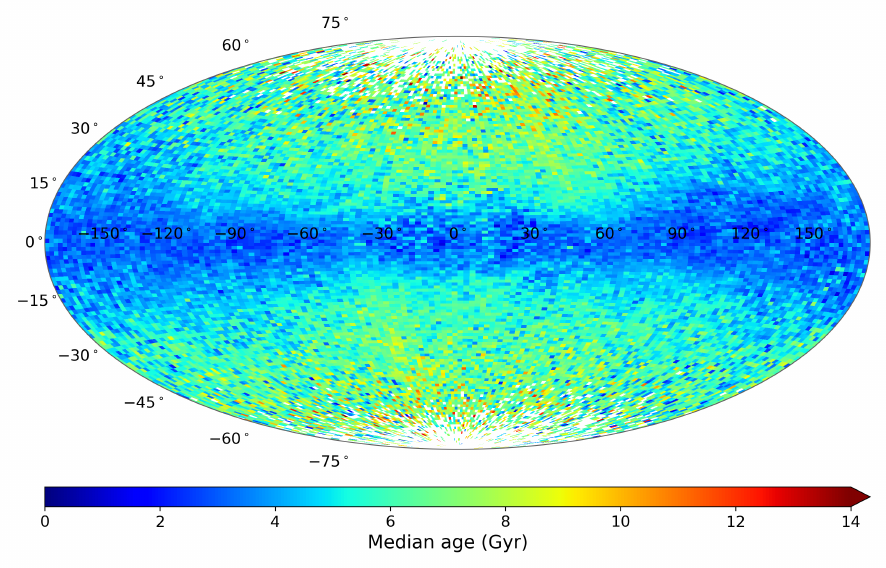}
 \caption{Full-sky map of median ages based on our age values for the golden sample (see text).}
 \label{fig:age_fullsky}
\end{figure*}

To transform the GSP-Spec $\afe$-$\feh$ plane, we converted the Gaia DR4 GSP-Spec [Fe/H] and [$\alpha$/Fe] to the APOGEE DR17 scale \citep{Majewski2017,Abdurrouf2022,GarciaPerez2016ASPCAP}, with a data-driven recalibration.
We built a training set by cross-matching APOGEE DR17 to Gaia DR4 on the source identifier. We kept APOGEE spectra with signal to noise greater than 70, excluding stars with the \texttt{STAR\_BAD} flag, leaving 168\,395 stars (101\,492 red giants and 66\,903 dwarfs and subgiants). We modelled APOGEE [Fe/H] and $\afe$ separately with a histogram-based gradient-boosted regression tree \citep{Friedman2001, Ke2017}. The inputs were the ten GSP-Spec quantities available for every star. These are the calibrated and ANN-based $\teff$, $\logg$, $\mh$, $\afe$, $\feh$, and the RVS per star signal-to-noise ratio (\texttt{rvs\_spec\_sig\_to\_noise}). Because the boosted predictions regress towards the conditional mean, we applied a linear de-stretch to $\afe$, fitted on the training set to remove the compression. Regression tree ensemble models do not extrapolate beyond their training, so we flag stars whose inputs fall above the 99.9th
percentile of the training set. We restrict our analysis to High-Quality (as defined in the DR4 data documentation, section 16.3.4.7), in-range red giants.

To test the model independently, we withheld all 11,786 stars in the APOKASC-3 catalogue \citep{Pinsonneault2025} from training, of which 99\% are giants. On these stars, the corrected values reproduce APOGEE DR17 with little to no bias ($<0.005$\,dex). The robust scatter is 0.038\,dex in [Fe/H] and 0.026\,dex in [$\alpha$/Fe]. The correction also restores the known dynamic range of [$\alpha$/Fe]; the slope against APOGEE is 0.96, compared with 0.58 for the input values. We also performed five-fold cross-validation on the training set and found that the precision decreased  at signal to noise below 40 and at [Fe/H]$<-1$, where training stars are sparse and the predictions are highly compressed. Finally, because the regression returns a conditional mean for each star, it suppresses star-to-star scatter. The high- and low-$\alpha$ sequences thus appear narrower and better separated than in the true underlying abundances.
In Figure~\ref{fig:alpha-feh}c we show the calibration result for the full golden sample, and draw a fiducial curve to distinguish the high- and low-$\alpha$ sequences used in the rest of the analysis.

\section{Stellar ages} \label{sec:ages}
To derive ages, we first used BASTA with the "Case4" BaSTI grid, which includes overshoot ($0.2H_p$), Reimers mass loss ($\eta=0.3$), and diffusion \citep[][Table 1]{Aguirre2022}\footnote{The adopted grid is the most appropriate for our sample among those available in BASTA.}.  As input, we used the GSP-Spec $\teff$, metallicity, and seismic-calibrated $\logg$ from \citet{Hon2026}, as well as our evolutionary state tags. 
Instead of interpolating between the solar-mixture and $\alpha$-enhanced (+0.4) stellar models, we applied the \citet{Salaris1993} correction, so we could use only the solar-mixture models.
However, we found that due to a $\teff$ offset between data and models, which is common, the inferred ages of about 40\% of the stars exceeded the age of the Universe. Applying an offset of about 100-140K minimised the difference between the inferred BASTA masses and those of the APOKASC-3 golden sample, but still resulted in about a quarter of the stellar ages exceeded the age of the Universe. 
From a representative test set of 600 stars, we did not find significant evidence for an $\afe$- or metallicity-dependent offset as discussed in \citet{Tayar2017} and \citet{Salaris2018}. However, we did find that the offset depended somewhat on evolutionary state.

Hence, we turned to a much simpler approach that largely bypasses the $\teff$ offset issue. We interpolated the (seismic-calibrated) spectroscopic masses from \citet{Hon2026} and our calibrated GSP-Spec metallicities directly onto the BaSTI stellar tracks, 
using $\logg$ to account for mass loss in the models and using the evolutionary state tags to select the appropriate part of each track\footnote{As the masses depend on $\teff$, our method is not completely unaffected by the $\teff$ offset.}. 
This is a robust approach because the masses are in good agreement with state-of-the-art `asteroseismic ensemble' benchmarks \citep{Hon2026}
\footnote{An even simpler approach that we tried was to interpolate  our input masses and metallicities onto the turn-off BaSTI models and adopt the turn-off age as the red giant age.  However, this leads to systematically too young ages because mass loss and the time from turn-off to the red giant phase are ignored.}. We derived the age uncertainties by bootstrapping.

\begin{figure*}
 \includegraphics[width=\textwidth]{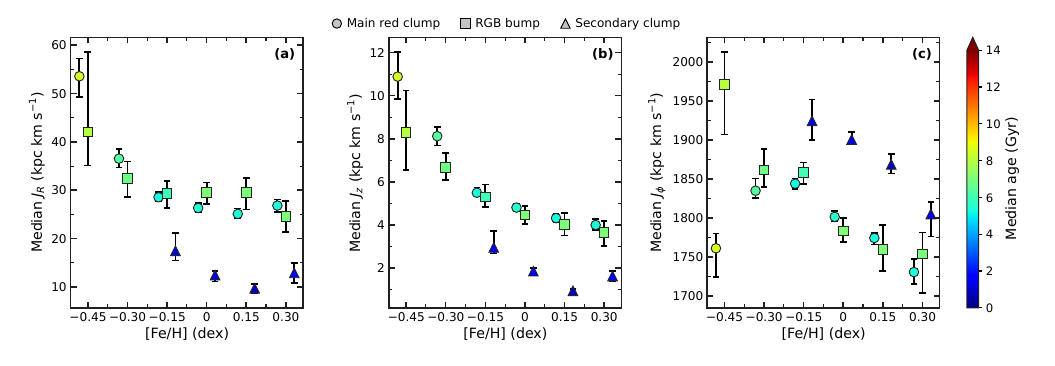}
 \caption{Median orbital actions as function of metallicity for the three main stellar evolution features indicated in Figure~\ref{fig:age_kiel}c.}
 \label{fig:feature-kinematics}
\end{figure*}

\subsection{Age validation}\label{sec:age-validation}
We first look at qualitative validation.
Figure~\ref{fig:age_kiel}a shows the ages in the $\afe$-$\feh$ plane. The older ages of the high-$\alpha$ population and the trend with metallicity agree with results from previous large samples
\citep{Ciuca2021,Anders2023}.
In Figure~\ref{fig:age_kiel}b we show the ages in a
Kiel diagram revealing clear astrophysical features that can also be seen in the narrow metallicity density map in Figure~\ref{fig:age_kiel}c.  These include the very old population of low-mass and low-metallicity "horizontal branch" stars, and the young population of helium core burning secondary clump stars with masses of approximately 2-3$\,$M$_\odot$ located on and above the red clump and horizontal branch \citep{Girardi1999}, as well as the more massive helium core burning stars ($M\gtrsim3.5\,\Msun$) sitting on top and above the red clump and horizontal branch \citep{Hon2026}. We also see the asymptotic giant branch bump near $\logg=1.8\,$dex. The only feature not revealed as a distinct age population is the red giant branch bump.

In Figure~\ref{fig:age_fullsky} we show our ages in a full-sky map where the median age in each bin is shown by its colour.  It shows the expected young population with more recent star formation along the Galactic plane and the older "thick disk" and halo population at higher latitudes.  We further see the flaring of the Galactic disk in the anti-centre direction.  The observed full-sky pattern demonstrates that the ages are reasonable, at least in a relative sense.

To further validate the ages we link them to Galactic orbits for distinct stellar evolution populations.   
We identified the three most populated evolutionary phases highlighted in Figure~\ref{fig:age_kiel}c across six metallicity bins.  For this we used our evolutionary state tags and imposed an additional mass cut ($M>2\Msun$) for the secondary clump. For the red giant branch bump we selected a $\pm0.1\,$dex interval in $\logg$ following the bump's location traced by \citet{Hon2026}.
To characterise the Galactic orbits of the three populations, we calculated their specific radial, vertical and azimuthal actions ($J_R$, $J_z$ and $J_\phi$). 
In this framework, younger populations tend to have smaller radial and vertical actions ($J_z$), consistent with nearly circular orbits close to the plane. Older populations tend to have larger radial ($J_R$) and vertical actions.

We used Astropy v8.0.1 \citep{Astropy2022} to transform Gaia astrometry, radial velocities and posterior-median distances to Galactocentric positions and velocities. We adopted $R_0=8.122\,$kpc, $z_\odot=20.8\,$ pc and a Solar Galactocentric Cartesian velocity of $(12.9,245.6,7.78)\,$km/s \citep{GRAVITY2018,BennettBovy2019}. We calculated the azimuthal action directly as $J_\phi=R\,V_\phi$, with positive $V_\phi$ denoting prograde rotation. For bound orbits, we estimated $J_R$ and $J_z$ using the Stäckel approximation of \citet{Binney2012}, implemented in galpy v1.12.2 \citep{Bovy2015}. We adopted the axisymmetric MWPotential2014 potential, scaled to $V_{\rm c}(R_0)=229\,$km/s. For each star, we estimated the focal length of the Stäckel coordinate system from derivatives of the potential at the star's present position $(R,z)$ \citep{Sanders12}. 
We did not propagate measurement uncertainties into the derived orbital quantities.

Figure~\ref{fig:feature-kinematics} demonstrates that the secondary clump is distinct from the others, as expected from its significantly younger age.  
It follows faster, flatter, more circular orbits around the Galaxy, suggesting a kinematically cool population. 
The overall trends with metallicity for all the populations follow a decline, as expected from an inside-out formation scenario of the Galaxy where the metal-poor stars trace older kinematically heated stars from the outer disk, while the metal-rich stars trace the inner Galaxy population.  
The exception to this trend is the most metal-poor bin of the main red clump (Figure~\ref{fig:feature-kinematics}c). 
As metallicity increases, the main clump changes from a population dominated by slowly rotating, vertically extended high-$\alpha$ stars to one dominated by low-$\alpha$ stars.
In summary, Figures~\ref{fig:age_kiel},~\ref{fig:age_fullsky}, and~\ref{fig:feature-kinematics} all suggest our ages agree qualitatively with expectations from stellar and Galactic evolution. In other words, the age chronology is as expected.

\begin{figure}
 \includegraphics[width=\columnwidth]{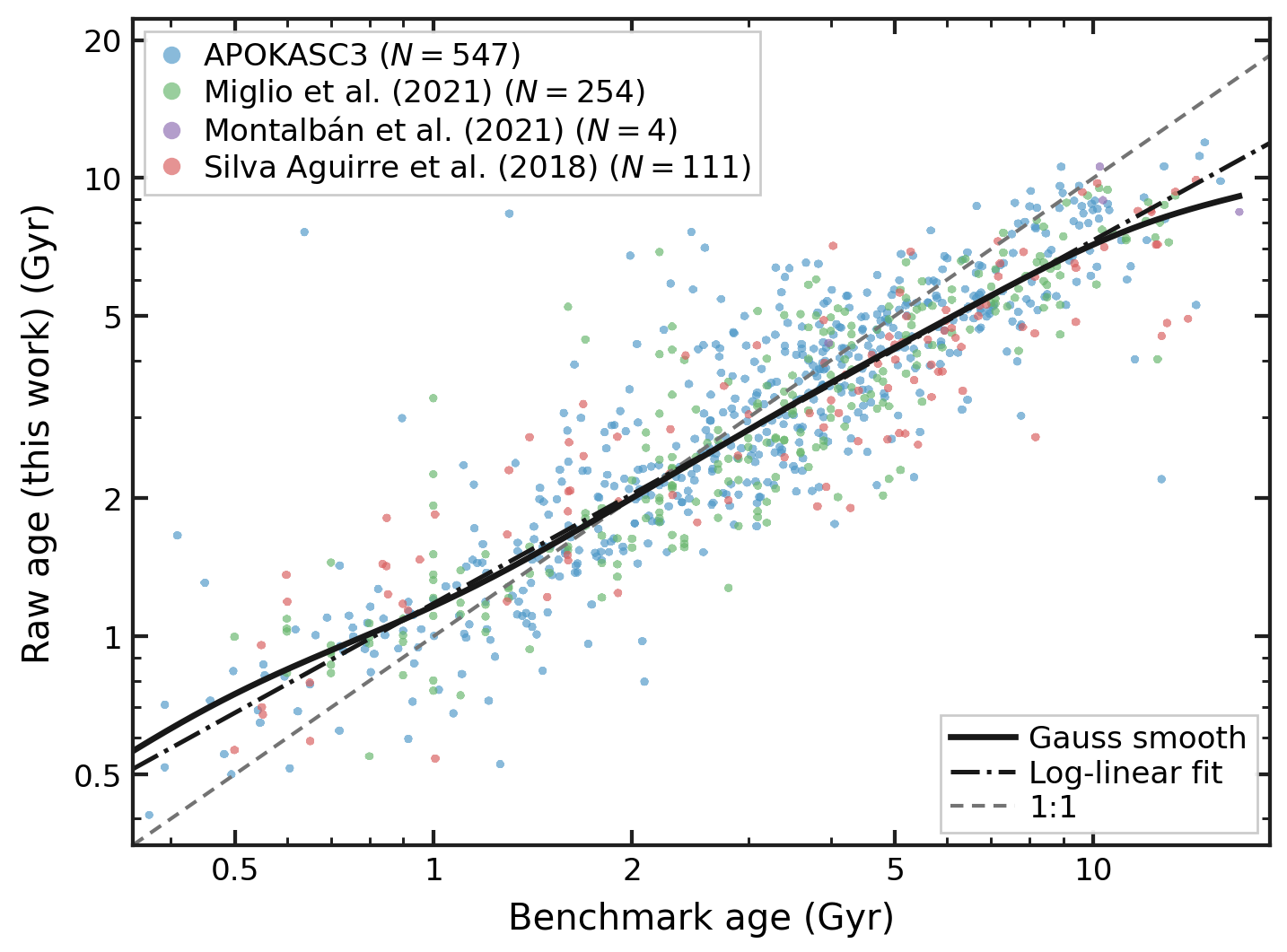}
 \caption{Our raw ages of the golden sample from interpolating masses from \citet{Hon2026} onto a BaSTI grid (see text) versus benchmark ages from asteroseismology.}
 \label{fig:age_comparison}
\end{figure}
Next, we compare our ages quantitatively with asteroseismic benchmarks (Figure~\ref{fig:age_comparison}).
The overall trend shows that we overestimate the ages of the youngest stars and underestimate those of the oldest stars relative to the benchmarks. Hence, our ages are compressed into a narrower age range.  We checked that this is not due to incorrect evolutionary state tagging.  

\begin{figure*}
 \includegraphics[width=\textwidth]{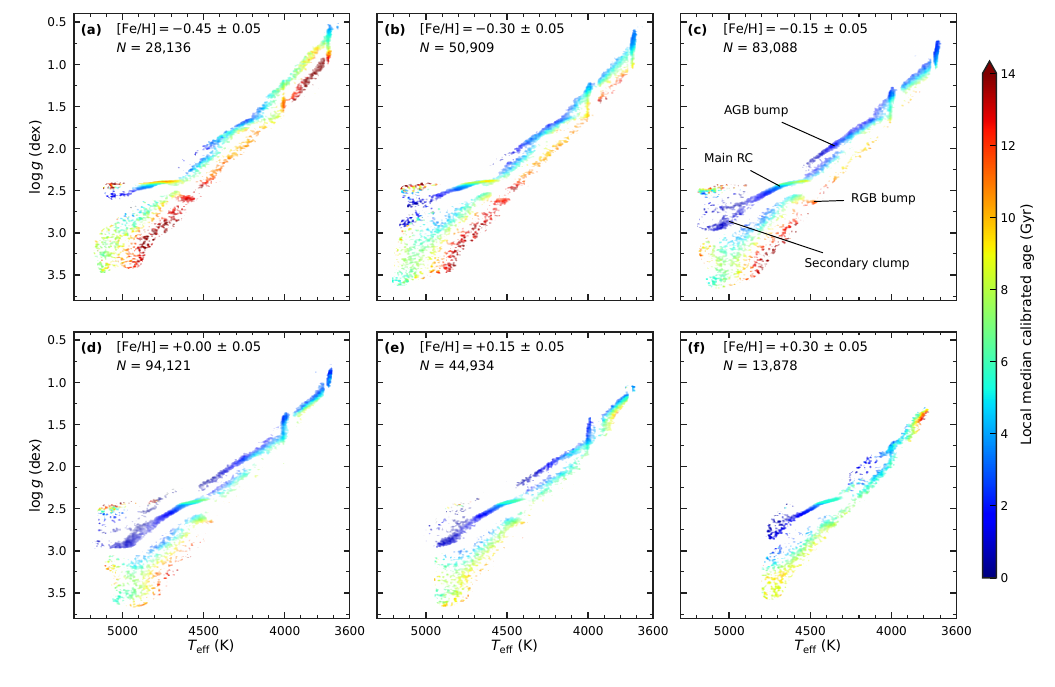}
 \caption{Kiel diagram of overdensities relative to the local background. 
 The colour scale is the median stellar age in six bins of $\feh$. 
 Key stellar evolution phases are indicated in panel (c) to guide the eye.}
 \label{fig:kiel_overdensity_age-colour}
\end{figure*}

Differences from the benchmark ages may arise from biases in the input masses that depend on evolutionary phase and metallicity.  The youngest stars 
have masses about 6\% lower than the seismic benchmarks, while the oldest stars
have masses about 7\% higher than the benchmarks. Given the mass-age relation for the 
young 
and old 
stars, correcting this mass offset would bring the age agreement to within 10\% at both ends of the age scale.  This strongly suggests that there is a systematic error in our input masses that depends on evolutionary phase or metallicity, and hence possibly in the $\logg$, $\teff$, or luminosity used by \citet{Hon2026} to derive the mass.
We therefore also report ages calibrated against the seismic benchmarks, using the linear dash-dotted fit 
in Figure~\ref{fig:age_comparison} to get our ages onto the seismic scale. 
After calibration, the scatter is 38\% relative to APOKASC-3 sample is and 33\% relative to \citet{Miglio2021}, while the scatter between those two seismic benchmarks is 15\%. 
This suggest random uncertainties of about 10\% in the benchmark ages and abourt 30\% in our ages for the overlap sample.
Our formal uncertainties across the golden sample ranges from about 15\% to 60\%. 

\section{Alpha bimodality in red giant branch, red clump, and asymptotic giant branch stars}\label{sec:cool-branch}
With our calibrated age and $\afe$, as well as Gaia kinematics, we now investigate the fine structure in the Kiel diagram and place it into a Galactic population context.

Figure~\ref{fig:kiel_overdensity_age-colour} shows the Kiel diagram for narrow metallicity bins where overdensities are enhanced by dividing a lightly smoothed density map by a more broadly smoothed version of the same map. The overdensity regions are colour-coded by age.
\begin{figure*}
 \includegraphics[width=\textwidth]{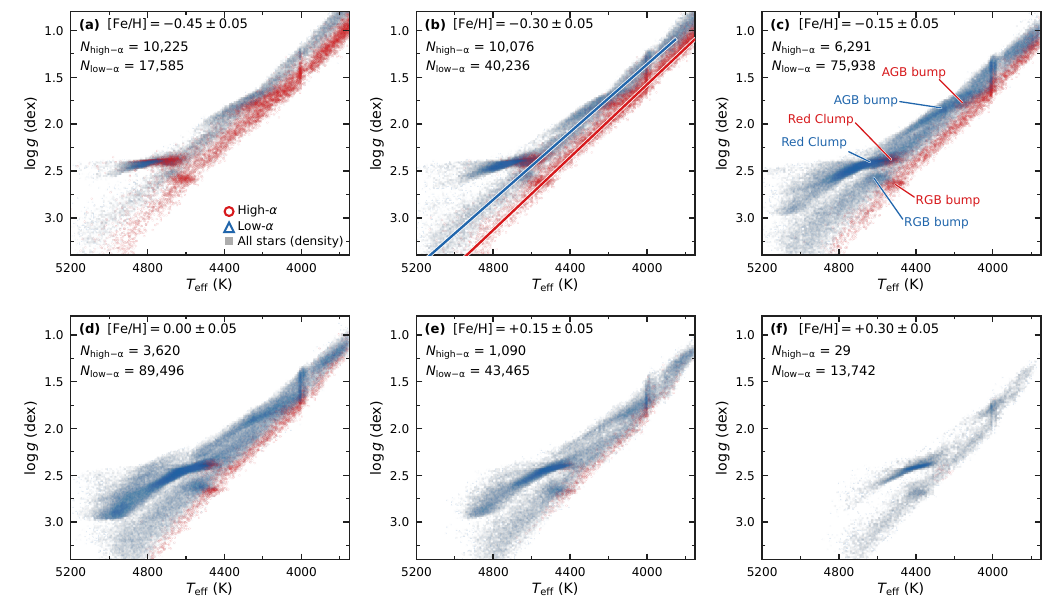}
 \caption{Kiel diagram in six bins of $\feh$. Stars are split into high (red) and low (blue) $\afe$ according to Figure~\ref{fig:alpha-feh}c. Panel (b) shows the linear fits to the high- and low-$\alpha$ red giant branch populations (cool branch $\teff=4372+515[\logg-2.3]$; hot branch $\teff=4519+554[\logg-2.3]$;  see text).}
 \label{fig:kiel_feh-split_high-low-alpha}
\end{figure*}
Perhaps the most striking feature is the strong bimodality in the red giant branch for sub-solar metallicities.  This was already seen to a lesser extent in Gaia DR3 data \citep{RecioBlanco2024}, but due to the improved Gaia DR4 results for larger samples and the seismic calibration by \citet{Hon2026}, it is now much clearer and has become obvious along the entire giant branch.  
\citet{RecioBlanco2024} interpreted the cooler branch as a population of thick-disk stars.  We see that it is distinct in age, in agreement with a thick disk interpretation; or perhaps more appropriately named, the high-$\alpha$ population, as illustrated by Figure~\ref{fig:kiel_feh-split_high-low-alpha}.
That figure also shows that the high-$\alpha$ population has a distinct red clump and asymptotic giant branch bump population in our sample (Figure~\ref{fig:kiel_feh-split_high-low-alpha}c).

\begin{figure}
 \includegraphics[width=\columnwidth]{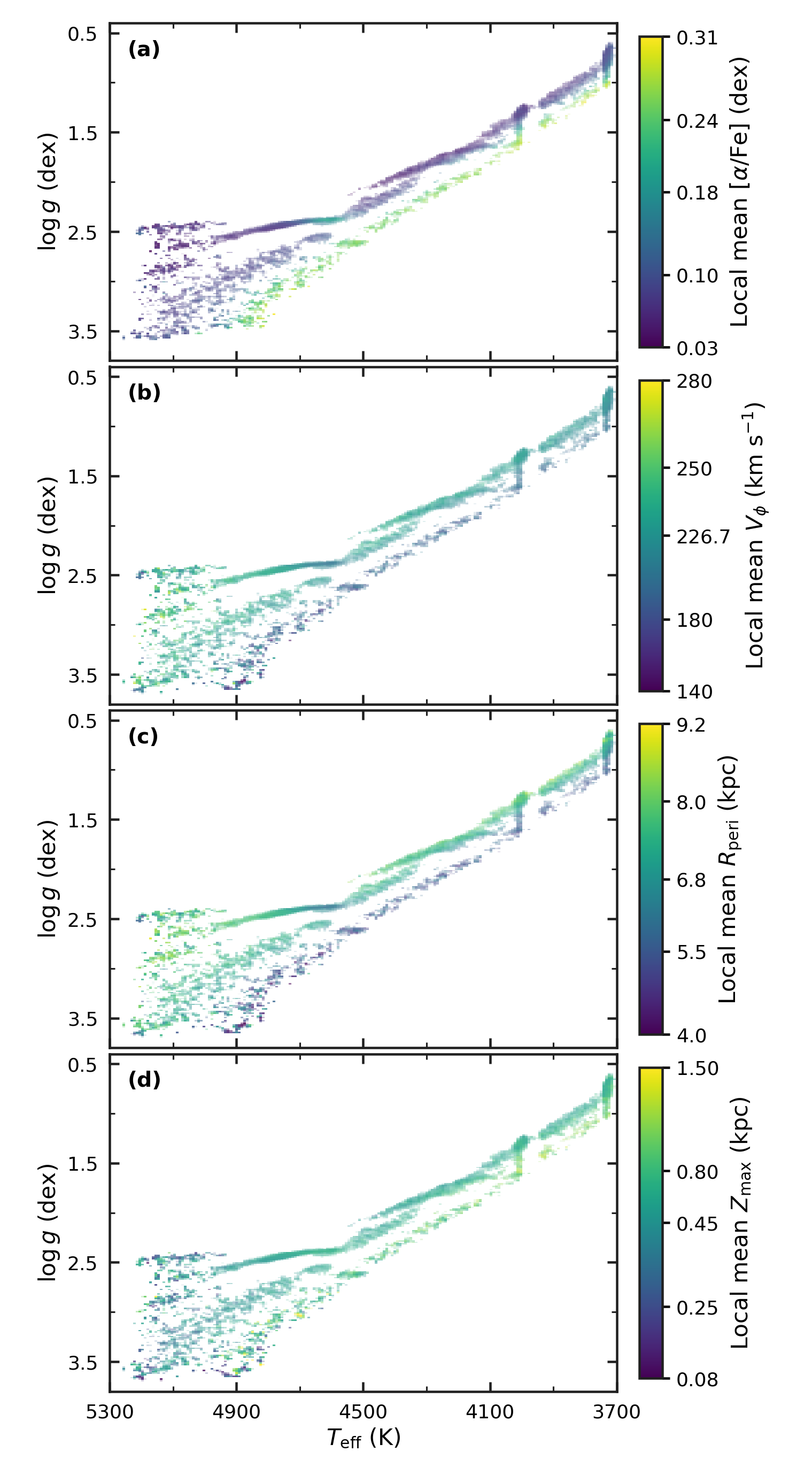}
 \caption{Kiel diagram for the $\feh=-0.3\,$dex population shown in Figure~\ref{fig:kiel_overdensity_age-colour}b, colour-coded logarithmically by (a) $\afe$, (b) azimuthal velocity, (c) pericentric radius, (d) and maximum orbital distance from the Galactic plane.}
 \label{fig:kiel_double-rdge_kinematic-colour-code}
\end{figure}
Following \citet{RecioBlanco2024}, we folded in Gaia DR4 kinematics to derive stellar azimuthal velocity ($V_\phi$), orbital radius at pericentre ($R_{\rm peri}$), and maximum distance from the Galactic plane ($Z_{\max}$).
We took $V_\phi$ directly from the Galactocentric velocities described in Section~\ref{sec:age-validation}. Using the same Galactic potential, we estimated $R_{\rm peri}$ and $Z_{\max}$ with the Stäckel approximation for orbital turning points implemented in galpy \citep{Mackereth2018}.  

In Figure~\ref{fig:kiel_double-rdge_kinematic-colour-code}, we show the Kiel diagram for the $\feh=-0.30\pm0.05\,$dex bin, colour-coded in turn by $\afe$ and each of the three kinematic quantities.  
It demonstrates that the cool red giant branch sample is moving more slowly around the Galaxy, 
reaching smaller Galactocentric pericentres 
and greater heights above the Galactic plane. 
We also found that cool-branch stars were more widely distributed in Galactic latitude, while their distances from the Sun were similar to those of main-branch stars. 
All this reinforces the interpretation that the cool branch is the high-$\alpha$ population of our sample with its kinematically distinct properties compared to the main red giant branch of low $\afe$ (thin disk) stars in agreement with \citet{RecioBlanco2024}.
Quantitatively, in this metallicity bin we find the cool branch has $\afe=0.245\,$
(as an average) while that of the main branch is $\afe=0.084\,$dex. 
The differences in the kinematic properties (cool minus main branch) are $\Delta V_\phi=-32.3\,$km/s, $\Delta R_\mathrm{peri}=-1.67\,$kpc, and $\Delta Z_\mathrm{max}=0.27\,$kpc (43\% higher). 

The cool branch is about $150\,$K cooler than the main branch, but with a significant $\logg$ dependence ($\Delta \teff=-147-39[\logg-2.3]\,$K with a conservative $\sigma(\Delta\teff)=10\,$K for $1.1<\logg<3.6$).
\begin{figure}
 \includegraphics[width=\columnwidth]{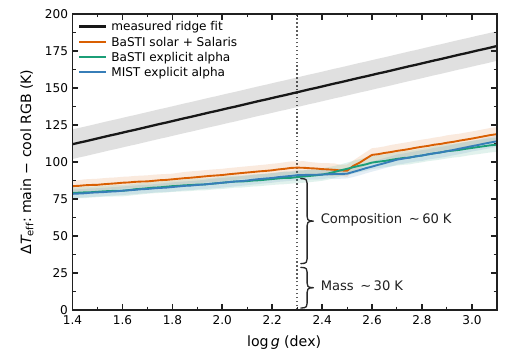}
 \caption{Temperature difference between the main (low-$\alpha$) and cool (high-$\alpha$) red giant branches, for $\feh=-0.30\,$dex. The black curve shows the measurement from Figure~\ref{fig:kiel_feh-split_high-low-alpha}b. The coloured curves shows the model-predicted $\teff$ difference between the high- and low-$\alpha$ branches (see legend and text for details). The shaded region shows the 1-$\sigma$ interval. The approximate model $\teff$ shifts caused by the mass and composition differences are indicated at $\logg=2.3\,$dex. The small kinks in the model curves are due to the red giant branch  bump.}
 \label{fig:dTeff_data_model}
\end{figure}
Given the observed $\afe$ difference of $0.1618\pm0.007\,$dex and mass difference of $-0.2127\pm0.007\,M_\odot$ between the two branches, 
our solar-mixture BaSTI models predict an average $\teff$ offset of $96\,$K (using the \citet{Salaris1993} calibration to get [M/H]), or $90\,$K when interpolating between the solar-mixture and $\alpha$-enhanced grids instead. 
The mass difference accounts for about $30\,$K, while the $\afe$ difference accounts for roughly $60\,$K.
Repeating this for MIST models, again $\afe$-interpolated, gave almost identical results (Fig.~\ref{fig:dTeff_data_model}).


\section{Mass loss on the red giant branch}

To complement Section~\ref{sec:cool-branch}, we now use our evolutionary state tagging, high- and low-$\alpha$ tagging, and ages for investigating the low end of the mass-metallicity plane.
\begin{figure*}
 \includegraphics[width=\textwidth]{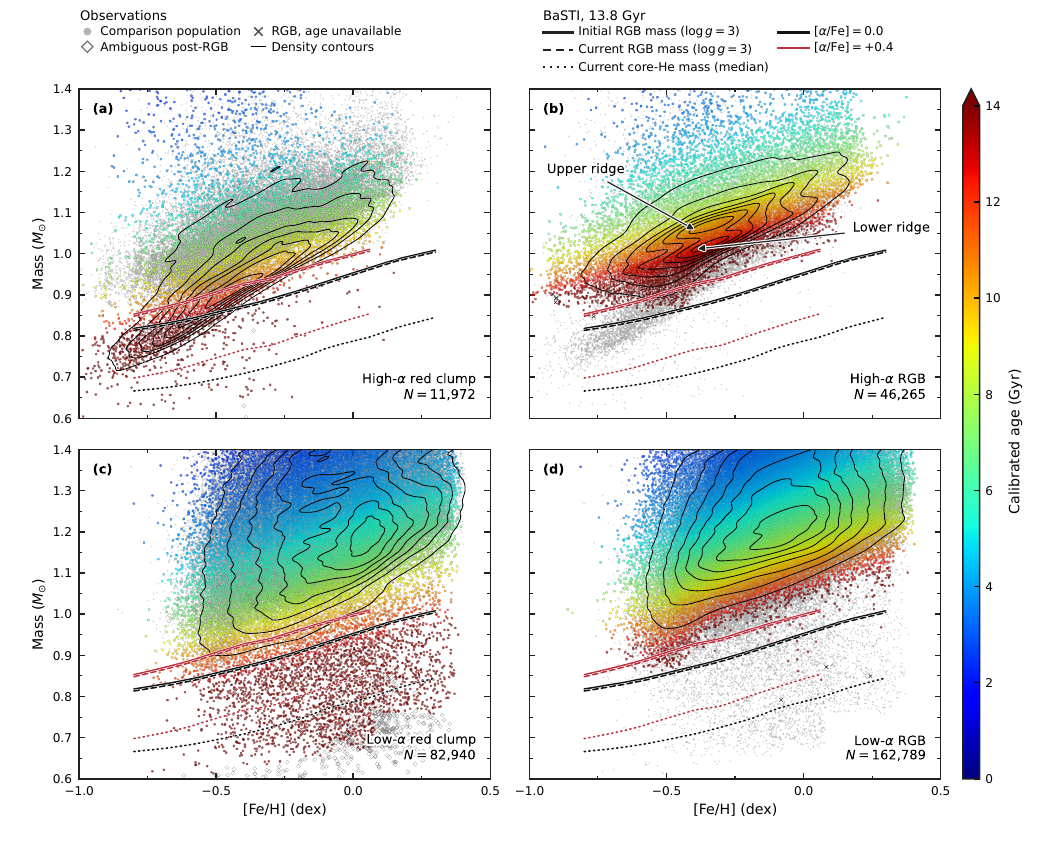}
 \caption{Mass-metallicity plane for the low-mass end of our sample. The curves show $13.8\,$Gyr BaSTI isochrones (see legend). (a) High-$\alpha$ red clump stars colour-coded by age. Grey symbols show the red giant branch stars for comparison.  (b) High-$\alpha$ red giant branch stars with the red clump as the comparison sample. (c) Low-$\alpha$ red clump stars. (d) Low-$\alpha$ red giant branch stars. Linear density contours are shown to guide the eye.}
 \label{fig:mass_vs_feh_alpha_split}
\end{figure*}

In Figures~\ref{fig:mass_vs_feh_alpha_split}a,b we show the mass-metallicity distribution for the high-$\alpha$ stars, while Figures~\ref{fig:mass_vs_feh_alpha_split}c,d show the low-$\alpha$ stars.
The high-$\alpha$ red clump stars form a low-mass, low-metallicity "spur"  (Figure~\ref{fig:mass_vs_feh_alpha_split}a). These old stars are analogous to horizontal branch stars in globular clusters.  They form a sharp lower mass boundary that has a relatively steep metallicity dependence. Stars below this boundary have possibly experienced extreme mass loss to a companion \citep{Li2022}.  To guide the eye, the curves show BaSTI $13.8\,$Gyr isochrones for solar-mixture and $\alpha$-enhanced models.  The small mass difference between the solid and dashed lines for the same $\afe$, illustrates the expected mass loss until the early red giant branch phase ($\logg=3\,$dex).  The difference between the dashed and dotted lines is the mass loss for the upper red giant branch.  

The red giant branch counterparts of the high-$\alpha$ population follow a low-mass boundary similar to the metallicity trend shown by the models (Figure~\ref{fig:mass_vs_feh_alpha_split}b).  
The mass difference between these stars and the red clump stars (of the same $\afe$, $\feh$, and age) is a purely observational measure of the mass loss along the red giant branch\footnote{An arguably small model-dependent difference in initial mass (hence age) between the two populations could be taken into account.}.
The difference in the mass-metallicity slope between the red giant branch and the red clump shows that mass loss is metallicity dependent \citep{LiYaguang25,Brogaard24}. 
The excess of low-mass stars at the base of the spur around $\feh=-0.5\,$dex in Figure~\ref{fig:mass_vs_feh_alpha_split}b is  misclassified red clump stars. This is confirmed by cross matching our sample to APOKASC-3, using its seismic classification. 
The contours show that there is a mass separation along the low-mass boundary, which will be discussed in Section~\ref{sec:double-ridge}.

The low-$\alpha$ population is much more diverse, with a large age spread.  These stars are therefore less concentrated in the mass–metallicity plane (Figures~\ref{fig:mass_vs_feh_alpha_split}c,d).  Among the red clump stars, we see a large fraction of stars below the isochrones (Figure~\ref{fig:mass_vs_feh_alpha_split}c, dotted lines).  These stars  have experienced more mass loss than the standard Reimers prediction with $\eta=0.3$, and hence are candidates for extreme mass loss.
A quantitative investigation into the mass loss is left for future work.

\subsection{Double mass ridge}\label{sec:double-ridge}
\begin{figure*}
 \includegraphics[width=\textwidth]{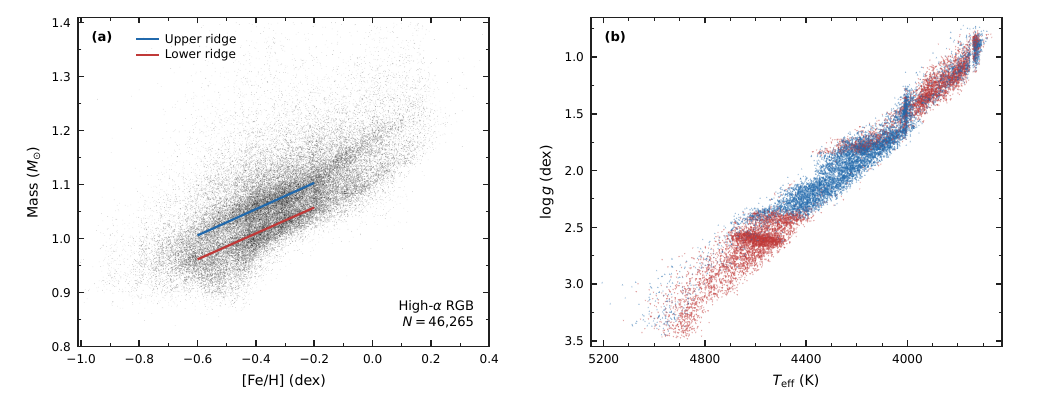}
 \caption{(a) Mass-metallicity plane for the high-$\alpha$ red giant branch stars. The lines show linear fits to the two visible ridges. 
 (b) Kiel diagram of stars whose masses lie within $0.0175\Msun$ of either fitted ridges.}
 \label{fig:double-ridge}
\end{figure*}

The double ridge near the low-mass boundary shown by the contours in Figure~\ref{fig:mass_vs_feh_alpha_split}b is unexpected. 
To highlight the feature, we show just the high-$\alpha$ red giant branch stars in Figure~\ref{fig:double-ridge}a.
The double ridge is likely an artefact caused by the machine-learning calibration of $\logg$. Three observations support this interpretation:
(1) It appears only for the high-$\alpha$ population on the red giant branch, even though red clump and all low-$\alpha$ stars also occupy the same parameter space (Figures~\ref{fig:mass_vs_feh_alpha_split}a,c,d)\footnote{The same is seen if we use APOGEE $\afe$ directly instead of our calibrated values.}. (2) The two ridges come from non-astrophysical distinct regions in the Kiel diagram (Figure~\ref{fig:double-ridge}b)\footnote{The $\teff$ boundaries that bracket the lower ridge stars on the upper red giant branch ($3750<\teff/\mathrm{K}<4000$) are GSP-Spec calibration boundaries that are visible as vertical overdensities in the Kiel diagram.}.
(3) We inspecting the asteroseismic benchmark masses for the \citet{Hon2026} training set. Although the mean seismic masses differ slightly between the two ridges, the seismic masses show no gap. 

More specifically, the effect of the $\logg$ calibration by \citet{Hon2026} produces sharp ridges because the $\logg$ calibration uses the same set of observables that go into estimating mass, and thus some of the errors may cancel. Each ridge probes a different radius or luminosity regime of the giant branch, with the lower edge of a ridge corresponding to the cool end of that regime. The intrinsically narrow parameter range of the high-$\alpha$ red giant branch thus naturally translates to a narrow range in the mass-[Fe/H] diagram. Altogether, the combined effects of error cancellation and a narrow parameter range leave the ridges appearing artificially sharp.
Despite this systematic for many of the high-$\alpha$ red giant branch stars ($\sigma_\mathrm{sys}(M)\lesssim3\%$), the masses are still good to within 15\%.

In summary, the high-$\alpha$ red giant branch population, which is an intrinsically highly correlated sample, is being forced into two preferred mass regions for a given metallicity due to slight systematics in the underlying Gaia data. The systematic uncertainty in mass we see ($<0.03\,\Msun$) requires errors of only $\Delta\logg=0.009\,$dex, or $\Delta(L/L)\approx3\%$, or $\Delta\teff=20\,$K.

\section{Solar siblings and evolved twins}
\begin{figure}
 \includegraphics[width=\columnwidth]{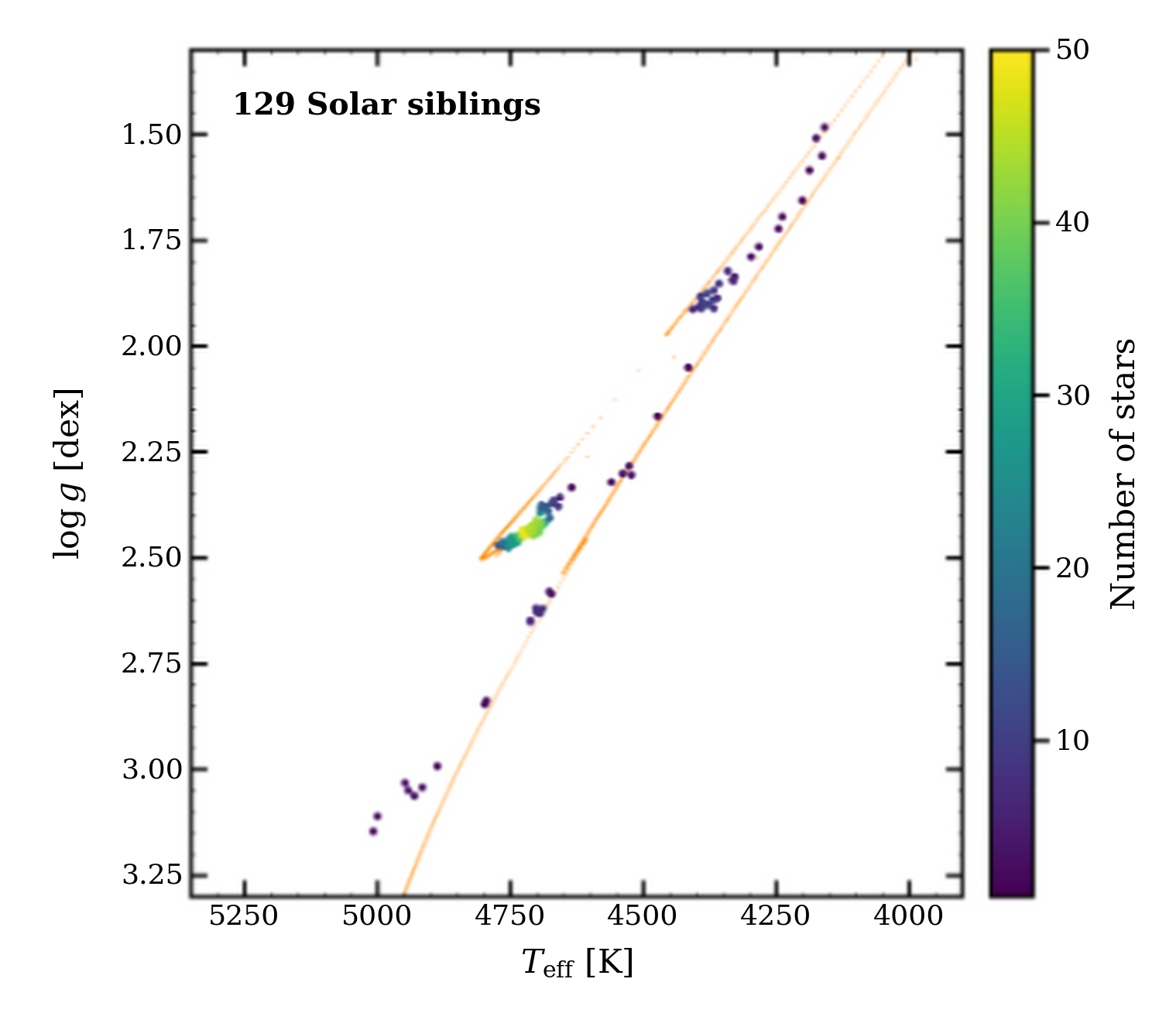}
 \caption{Kiel diagram of the solar siblings within our golden sample. A BaSTI solar isochrone is shown to guide the eye.}
 \label{fig:SolarSiblins}
\end{figure}
\begin{figure}
 \includegraphics[width=\columnwidth]{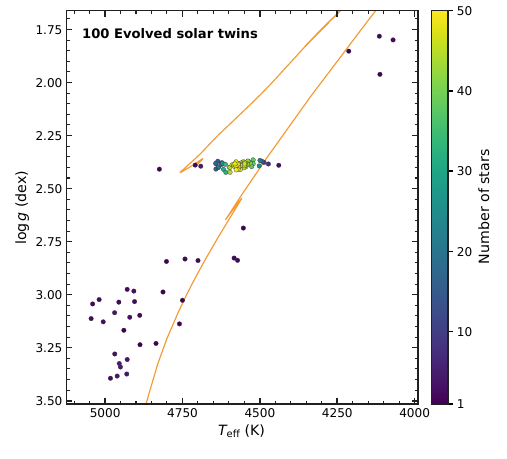}
 \caption{Kiel diagram of the evolved solar twins within our golden sample. A BaSTI $M_\mathrm{initial}=1.00\,\Msun$, solar composition track from the grid used in Section~\ref{sec:ages} is shown to guide the eye.}
 \label{fig:SolarTwins}
\end{figure}
Given the relatively precise masses, ages, and chemical compositions for our golden sample, we can select a high-fidelity set of solar sibling candidates. Solar siblings, that is, stars that formed in the same cluster as the Sun, are now spread widely throughout the Galaxy. Finding them can shed light on the Sun's bithplace \citep{JBH2010}.  In the past such efforts have focused on main-sequence stars and subgiants \citep[e.g.][]{Adibekyan2018}. Where giants have been included, their age uncertainty tend to be large ($\sim2\,$Gyr) \citep{Webb2020}. 

By definition, solar siblings should have the same chemical composition and age as the Sun. Therefore we have imposed the following conditions to our stellar sample:
\begin{itemize}
    \item $\feh=0.0 \pm$ 0.015~dex 
    \item $\afe=0.0 \pm$ 0.015~dex 
    \item $\sigma_{\feh} <$ 0.015~dex 
    \item $4.3<\mathrm{age/Gyr}<4.8$ (within about 5$\%$ of the solar age)
\end{itemize}

We obtain a total of 129 stars that can be regarded as evolved solar sibling candidates located within 1~kpc of the Sun. Their orbital pericentres span Galactic radii in the range 4.5$-$8.7~kpc, while their apocentres are within 7.3$-$12.1~kpc. Figure~\ref{fig:SolarSiblins} presents the Kiel diagram of the selected solar sibling candidates, along with a BaSTI solar isochrone. A positive shift of 30 K has been applied to the GSP-Spec calibrated $\teff$ values to match the evolutionary locations of the model. The solar sibling candidates trace a narrow evolutionary path, with larger concentrations of stars in the red clump and the asymptotic giant branch bump, as expected.  There is possibly also a hint of the red giant branch bump, sitting slightly lower than predicted by the model, which is a common mismatch of standard stellar models \citep{Khan2018}. Further investigation of the abundances of different chemical elements would help to better determine whether these stars belonged to the Sun’s birth cluster. 

Instead of the higher-mass same-age siblings, we can also select evolved solar twins -- stars that shared the current solar properties when they were on the main sequence. In other words, these stars illustrate the red giant stages through which the Sun will evolve. This was previously done for main-sequence stars and subgiants by \citet{SilvaAguirre2011} using asteroseismology.  

For each star, we used its evolutionary state and $\logg$ to estimate the current mass and surface $\feh$ expected for a solar progenitor on a $1.0\,\Msun$ BaSTI track with Reimers $\eta=0.3$, taking the present-day model Sun as the abundance reference. Here we used the same selection tolerances in $\feh$ and $\afe$ as for the solar siblings now centred on the track-predicted surface value. The predicted current mass had to fall within the 16th–84th percentile interval of the measured mass. Of the 156 candidates meeting these criteria, we retained the 100 with the smallest fractional mass uncertainties, comprising 35 red giant branch and 65 red clump stars, as shown in Figure~\ref{fig:SolarTwins}.

\section{Discussion and conclusions}
We derived ages for 481,888 stars in our golden sample. 
Interpolating in mass reduced the sensitivity of the ages to the offset between observed and model temperatures, although small systematic errors in mass remain. Our masses are about 6\% lower at the young end of the seismic comparison and 7\% higher at the old end. Both effects compress the raw age range. The calibration in Figure~\ref{fig:age_comparison} corrects this mean trend. On the same stars, the scatter in calibrated age is 33\% relative to \citet{Miglio2021} and 38\% relative to APOKASC-3, compared with 15\% between these two seismic benchmarks.  Our catalogue contains roughly two orders of magnitude more stars than typical asteroseismic age catalogues, partly offsetting the larger individual age uncertainties.

Our evolutionary tags agree with seismic mixed-mode classifications for at least 90 per cent of the stars in the APOKASC-3 overlap. This comparison covers only part of the Gaia parameter range. Our evolutionary-state tagging is particularly uncertain at the very cool edge of the clump, near the asymptotic giant branch bump, and potentially at extreme masses and metallicities. Our abundance calibration also limits what can be inferred about the high- and low-$\alpha$ populations. It recovers their separation on the APOGEE scale, but suppresses star-to-star scatter and thereby narrows the abundance sequences. Below \([\mathrm{Fe/H}]\simeq-1\), the scarcity of training stars further limits the calibration.

We identify a population of stars in the Kiel diagram (the entire red giant branch, red clump and asymptotic giant branch bump) that is distinct from the main red giant population.  It is older, higher in $\afe$, and kinematically hotter than the main population, in agreement with previous results \citep{RecioBlanco2024}. It is also cooler than the main population, showing a $\logg$-dependent $\teff$ offset, which is not fully explained by stellar model predictions.

In the mass-metallicity plane we identify different slopes with metallicity of the low-mass boundaries for red giant branch stars compared to red clump stars, which we interpret as evidence for metallicity-dependent mass loss on the red giant branch. There is also evidence that the mass loss is different in the high- and low-$\alpha$ populations, and we see a large number of stars that are candidates for extreme mass loss through interaction with a companion. Independent seismic masses and evolutionary states for these low-mass stars, together with a search for binary companions, would help distinguish unusually strong red giant branch winds from stripping by a companion.

We also identify a small but noticeable artefact in the masses adopted in this work.  We see a double ridge in the mass–metallicity plane of the high-$\alpha$ red giant branch population, which  warrants caution. It signifies a systematic mass error of less than 3\% for some of the high-$\alpha$ red giant branch stars, which should be compared to the overall random mass uncertainty of 15\%. It is likely caused by systematics in one or more of the Gaia inputs ($\logg$, $L$, $\teff$, $\feh$).

Finally, we show that our golden sample contains 129 solar sibling candidates and 100 evolved solar twins. Although their confirmation would require further investigation of their individual chemical abundances, the precision of our stellar masses and ages is a remarkable feature of our selection criteria, as precise chemical abundances alone are not sufficient to select a clean sample. \cite{Ness2018} demonstrated that, at solar metallicity ($\feh=0.00\pm0.02\,$dex), 1$\%$ of the field star pairs can have indistinguishable chemical abundances at a 0.03 dex precision level. Therefore, the selection of stars presented here can be considered a robust set of evolved solar sibling candidates and evolved solar twins within 1~kpc of the Sun.

\section*{Acknowledgements}
D.S. is supported by the Australian Research Council (DP250104267). 
This work has made use of data from the European Space Agency mission
\textit{Gaia}, processed by the Gaia Data Processing and Analysis Consortium.

\section*{Data availability}
The GSP-Spec parent catalogue is distributed as part of Gaia Data Release 4 \citep{Palicio26}. 
The adopted $\logg$ and masses are published in \citet{Hon2026}.
Our full catalogue of evolutionary states, calibrated $\afe$ and $\feh$, raw and calibrated ages, and kinematics is available in electronic form here [Link to be put by journal/publisher after acceptance.].

\bibliographystyle{mnras}
\bibliography{references}


\label{lastpage}
\end{document}